\documentclass[conference,10pt]{IEEEtran}
\IEEEoverridecommandlockouts
\usepackage{cite}
\usepackage{amsmath,amssymb,amsfonts}
\usepackage{algorithmic}
\usepackage{enumitem}
\usepackage{graphicx}
\usepackage{textcomp}
\usepackage{xcolor}
\usepackage[linesnumbered,ruled,vlined]{algorithm2e}
\usepackage{float}
\usepackage{hyperref}
\usepackage{comment}
\usepackage{setspace}
\usepackage{xurl}

\usepackage[font=small,skip=2pt]{caption}
\usepackage{fancyhdr}
\title{C-PCP:\underline{C}orrelation-Aware \underline{P}roportional \underline{C}ritical \underline{P}ath Scheduling for Input-Sensitive Serverless Workflows}

\author{G Vasantha Reddy, Chandrashekhar Dharmarajan, Suvarthi Sarkar, Aryabartta Sahu \ \\Indian Institute of Technology Guwahati, India \quad Email: \{r.vasantha, chandrashekhar, s.sarkar, asahu\}@iitg.ac.in}
\begin{document}
%\setstretch{1.01}
\maketitle

\begin{abstract}
Serverless computing is a cost-effective, on-demand paradigm for deploying application workflows, but it faces a key challenge in efficient resource allocation. Platforms must provision resources that satisfy Service Level Objectives (SLOs) while minimizing operational cost. In real workflows, execution time depends on input size, but most approaches are input-agnostic, causing SLO violations for large inputs and over-provisioning for small ones. Recent input-aware schedulers still rely on static averages along the critical path, failing to capture dynamic, input-dependent dataflow across stages. 

In this work, we propose a Correlation-Aware Proportional Critical Path (C-PCP) method that employs a dynamic, input-aware weighting model derived from online profiling data. A correlation matrix captures statistical dependencies between the input and output sizes of sequential functions, enabling dynamic critical path computation, more accurate sub-SLO allocation, and improved resource profile assignment. Additionally, we develop a dynamic programming based theoretical lower bound to provide a rigorous performance benchmark. For experimental validation, workflow task profiling data is collected from execution traces on a Knative-based testbed deployed over Kubernetes, ensuring realistic modeling of workflow behavior. We evaluate the proposed approach on diverse real-world and synthetic workflows, demonstrating consistent improvements over state-of-the-art methods in both SLO satisfaction and cost efficiency.

\end{abstract}

\begin{IEEEkeywords}
Serverless, workflow, SLO, cost, profiling, FaaS
\end{IEEEkeywords}

\section{Introduction}

\IEEEPARstart{S}{erverless} computing is gaining widespread attention in modern cloud environments due to its ease of use. Serverless platforms provide a high level abstraction of resource provisioning and server management by automatically deploying application workflows, allowing users to focus solely on application logic development. Major serverless platforms include Amazon AWS Lambda \cite{lambda}, Google Cloud Functions \cite{gcp}, and Microsoft Azure Functions \cite{maf}.

In Function-as-a-Service (FaaS), also known as serverless computing, users or developers are typically allowed to select the amount of memory resources allocated to a function. Resource profiles, which define memory and corresponding virtual CPU (vCPU) allocations, are assigned to each function based on predefined memory–vCPU configuration rules. Although FaaS simplifies workflow deployment on serverless platforms, determining the appropriate resource configuration to satisfy service level objectives (SLOs) while minimizing operational cost remains a significant challenge \cite{survey1,survey2}.

Tuning resource profiles for workflow functions to satisfy SLOs is typically approached in two ways: offline profiling and online dynamic adaptation. In offline profiling systems, functions are executed under varying resource profile configurations and input sizes to construct performance models that guide the selection of appropriate profiles. Several systems employ graph based methodologies to model and optimize workflow functions \cite{graph1,graph2}, whereas others utilize max-heap based strategies \cite{heap} or Bayesian optimization techniques \cite{bayes}.

In contrast, online approaches dynamically monitor function execution and adjust resource allocations in real time. Online systems rely on historical or live data monitoring for future function execution. Statistical models such as bayesian optimization, prediction models are to reduce resource configuration set for function allocation. However, these models require time to learn accurate performance characteristics, during which SLO violations may occur. Consequently, a limited number of initial violations must be tolerated to enable effective model training \cite{online1,online2}.
\nocite{suavrthi_faas_2}
Current approaches often either over provision or under provision the resources for functions, and this unpredictability poses a significant challenge. For large inputs, a configuration optimized for typical input sizes becomes severely under provisioned, leading to poor performance and SLO violations \cite{overprovision, owl}. Conversely, for common smaller tasks, a configuration tuned for worst case (i.e., largest input) scenarios is substantially over provisioned and thus cost inefficient. This observation highlights a central limitation of contemporary serverless computing systems: the inherent tradeoff between minimizing cost and ensuring performance guarantees in the presence of diverse, input variant workloads \cite{astra}.

Examples of serverless applications with highly variable input data sizes include log processing pipelines (e.g., hourly or daily log aggregation), video processing workflows with fluctuating video length, bitrate and resolution, and traffic video analytics tasks such as object detection and face detection.

The main contributions of this work are as follows:

\begin{itemize}

    \item We formulate a dynamic SLO-aware resource profile selection problem for serverless workflows, explicitly incorporating input size variability to guide efficient resource allocation. 
    \item We conduct extensive profiling by executing real-world workflow functions on a Knative-based Kubernetes testbed across diverse input sizes and resource configurations, enabling accurate measurement of execution time and cost characteristics. 
   \item We construct an initial correlation matrix from the collected profiling data to capture the input-output relationships among workflow functions. Since the output of one node typically serves as the input to subsequent nodes, these correlations have a significant impact on both the execution time and cost of individual tasks as well as the overall workflow. To maintain accuracy, the correlation model is continuously updated at runtime using online observations, enabling more precise and adaptive performance estimation during workflow execution.
    \item We propose a Correlation-Aware Proportional Critical Path (C-PCP) heuristic that leverages this correlation model to compute a dynamic, input-sensitive critical path. This enables more precise sub-SLO allocation and cost-efficient resource configuration selection. 
    \item We develop a dynamic programming formulation to derive a theoretical lower bound, providing a principled benchmark for evaluating the effectiveness of practical heuristics. 
    \item We evaluate the proposed approach on a diverse set of real-world and synthetic workflows, demonstrating consistent improvements in cost efficiency and SLO satisfaction compared to state-of-the-art methods. The real-world workflow traces are generated using Knative-based Kubernetes testbed and used for the experiments.
\end{itemize}

\section{Literature Review}

The literature review is organized into three thematic areas: (1) function level modeling and resource optimization, (2) workflow level optimization with a focus on SLO satisfaction and cost reduction, and (3) FaaS in edge-cloud systems. Each area is discussed in detail below.

\subsection{Function Level Modeling and Resource Optimization}

Early work on serverless performance primarily targets per-function resource tuning using profiling or prediction models. Alipourfard et al. \cite{bayes} uses bayesian optimization to efficiently search configuration spaces with few samples, while Zubk et al. \cite{online1} apply search based methods to select memory allocations that balance cost and runtime, but focuses on single functions. Practical tools such as AWS Lambda Power Tuning \cite{awspower} provide performance-cost tradeoff analysis, and learning based approaches that map CPU-memory to runtime using regression for configuration recommendation \cite{cputime,sizeless}. Overall, these techniques improve individual function efficiency but typically ignore input size variability and inter-function dependencies in workflows.

\subsection{Workflow Level Optimization, SLO Satisfaction, and Cost Reduction}

Prior work has explored optimization of serverless workflows modeled as DAGs to improve latency and cost under SLO constraints. Safaryan et al. \cite{slam} selects memory configurations using an iterative bottleneck upgrade strategy to reduce cost and latency while satisfying workflow level SLOs. Wei et al. \cite{stepconf} jointly optimize parallelism and resource allocation and introduce configuration aware pre-warming to mitigate cold starts. Lin et al. \cite{prcp} propose a Probabilistically Refined Critical Path (PRCP) model that leverages transition probabilities and profiling data for improved latency and cost prediction. Pusztai et al \cite{chunkfunc} introduces input aware configuration selection using a Bayesian Optimization profiler and the Proportional Critical Path heuristic for SLO-aware workflow tuning. Similarly, Elgamal et al. \cite{graph1} formulates a constraint shortest path problem over an augmented cost graph to jointly optimize placement, fusion, and sizing. However, most of these approaches assume fixed or representative inputs, limiting their robustness for heterogeneous, data dependent workloads.

\subsection{FaaS in Edge-Cloud Systems}

Recent work on distributed and hybrid FaaS platforms highlights the difficulty of resource configuration in edge-cloud environments, where latency constraints, data locality, and limited compute capacity shape execution decisions. Fresa et al. \cite{c4} study ML inference scheduling across the edge-cloud continuum using predictors to estimate makespan and decide offloading while balancing delay and cost to meet SLOs. Curino et al. \cite{hydra} target cold-start reduction and performance improvements in distributed serverless platforms via optimized resource allocation.

Cost efficient execution has also been explored. Yu et al. \cite{faasdeliver} propose a cost aware function delivery policy that achieves savings with few optimization trials, while Zhang et al. \cite{mocha} in Mocha uses federated learning to schedule chained functions across geo-distributed regions to reduce tail latency. Overall, these works emphasize adaptive configuration in heterogeneous FaaS infrastructures, but many are specialized (e.g., ML inference or geo-distributed placement) and do not generalize well to arbitrary workflows with highly variable, data dependent inputs.

\subsection{Limitations of State-of-the-Art Approaches}

Prior work highlights the importance of intelligent resource management in serverless systems; however, most frameworks overlook input dependent variability when selecting resource profiles. Pusztai et al \cite{chunkfunc} in Chunkfunc addresses this issue by introducing input aware configuration selection using a Bayesian Optimization profiler and the Proportional Critical Path (PCP) heuristic for SLO aware workflow tuning. However, PCP relies on a static, grand average critical path, which fails to capture the actual data flow and input driven behavior of workflow functions.

Many existing approaches either ignore input size entirely or rely on performance models that require extensive profiling or long term monitoring \cite{graph1,graph2,heap,bayes,online1,online2,stepconf, hydra,asyfunc,faasdeliver}, resulting in delayed adaptation and potential SLO violations. Although input aware heuristics such as PCP improve upon purely static approaches, their reliance on averaged estimates obscures how different input sizes propagate through workflows and affect downstream workloads. For instance, a large input to a video splitting function may produce multiple large outputs, significantly altering subsequent processing requirements.

This limitation motivates the proposed approach, which introduces a dynamic, correlation aware critical path estimation strategy that captures input dependent data flow, enabling more accurate subSLO allocation and more effective resource configuration than existing PCP based methods.

\section{System Model and Problem Formulation}

\begin{figure}[tb!]
    \raggedright
    \includegraphics[width=0.48\textwidth]{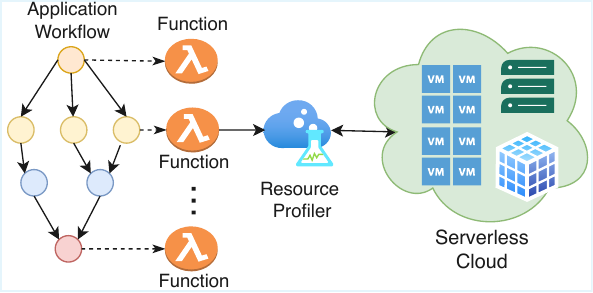}
    \caption{System Model}
    \vspace{-0.2cm}
    \label{fig:system_model}
\end{figure}

\autoref{fig:system_model} illustrates the system model of the considered serverless computing environment. Users submit the application workflows to the service provider, where each workflow is represented as a directed acyclic graph (DAG) composed of multiple serverless functions with explicit invocation dependencies. Upon receiving a workflow, the service provider invokes the resource profiler allocator, which is responsible for selecting suitable resource profiles for each function based on its characteristics and execution requirements. The selected resource profiles are drawn from a predefined pool of available configurations and are used to schedule function executions on the underlying cloud platform.

\begin{comment}

%table starts here
\begin{table}[tb!]
\centering
\caption{Description of Symbols}
\label{tab:system_symbols}
\begin{tabular}{ |l|l| } 
  \hline
  \textbf{Notation} & \textbf{Definition} \\
  \hline
  $f_i$ & Serverless function \\ \hline
  $p$ & Resource profile \\ \hline
  $P$ & Set of all available resource \\
      &  profiles $p_i$ on the platform \\ \hline
  $x^f_p$ & Function $f_i$ deployed with resource profile $p_i$ \\ \hline
  $|d|$ & Size of input data $d_i$ \\  \hline
  $SLO(x^f_p, d)$ & SLO value (time) of $x^f_p$ when \\
    &  executed with input $d$ \\  \hline
  $C(x^f_p, d)$ & Cost of executing $x^f_p$ with input $d$ \\  \hline
  $TP_f$ & Top performance profiles for function $f_i$ \\  \hline
  $W = G(F, E)$ & Workflow represented as DAG \\  \hline
  $L$ & The set of disjoint levels in the DAG $W$ \\  \hline
  $l_k$ & A specific level $k$ in the DAG \\  \hline
  $S_L$ & Set of all level-wise SLOs for the workflow \\  \hline
  $req^{slo}_{l_k}$ & Cumulative SLO required for each level $l_k$ \\  \hline
  $P_W$ & Set of selected resource profiles $\forall f_i \in W$ \\  \hline
  $D_W$ & Set of input sizes for a specific  \\
      &  workflow invocation $\forall f_i \in W$ \\  \hline
\end{tabular}
\end{table}

\end{comment}

\subsection{Serverless Workflow Description}

Users submit serverless applications, referred to as workflows, to the serverless platform. Let $W$ denote a workflow, which is modeled as a directed acyclic graph (DAG) $G = (F, E)$. Here, $F = \{ f_0, f_1, \ldots, f_n \}$ represents the set of serverless functions comprising the workflow, and $f_0$ and $f_n$ denotes entry and exit nodes of the workflow. Let $E = \{ (f_i, f_j), \ldots \}$ denote the set of invocation dependencies of functions, where the output data of function $f_i$ serves as the input data for function $f_j$. Functions in the DAG are partitioned into disjoint levels based on the longest path from start node (All edge weights considered as 1). Let $L = \{ l_0, l_1, \ldots, l_{\max} \} $ denote the set of levels in the DAG. A function $f_i \in F$ is assigned to level $l_k$ if the longest path from the start node $f_0$ to $f_i$ consists of $k$ edges.
\nocite{roy_hipc}

Let $P = \{ p_1, p_2, \ldots, p_{\max} \}$ denote the set of available resource profiles (or configurations) provided by the serverless platform, resource profile is a pair of memory and virtual CPU resources (e.g., 128 MB/ 1 vCPU, 256 MB/ 2 vCPU, etc.). Each function $f_i \in F$ is scheduled on a particular resource profile $p_i \in P$ according to its resource requirements. Let $f_{i}^{p_j}$ denote a specific function instance $f_i$ scheduled with resource profile $p_j$. Let $d_i$ denote the input data for an invocation of function $f_i$, with size $\lvert d_i \rvert$. The size of the output produced by $f_i$, which serves as the input to a successor function $f_j$, is dynamic and cannot be determined prior to execution.

Service provider assign a set of resource profiles $P_W = \{(f_0, p_0), \ldots, (f_n, p_n)\}$, for a specific workflow execution, which is defined by its set of input sizes $D_W = \{|d_0|, |d_1|, \dots, |d_{|F|}|\}$.

\subsection{Level-wise Deadline Constraint Modeling}
To enforce end-to-end SLO constraints, these workflow level requirements are decomposed into a set of level wise SLOs, denoted by $S_L = \{ s_{l_0}, s_{l_1}, \ldots, s_{l_{\max}} \}$. Each $s_{l_k} \in S_L$ specifies a hard cumulative sub-deadline for all functions assigned to level $l_k$. Consequently, the aggregated SLO metric from the start node $f_0$ to any function $f_i \in l_k$ must not exceed the corresponding subSLO deadline $req^{slo}_{l_k}$.

Let $\mathcal{PT}(f_i)$ be the set of all simple paths from function $f_i$ to $f_k$. For any single path $Path \in \mathcal{PT}(f_i)$, the cumulative SLO metric value is defined as the sum of the SLO metrics of all functions along that path.
\begin{equation}
M(Path_W, P_W, D_W) = \sum_{f_i \in Path_W} SLO(f_{i}^{p_i}, d_i)
\end{equation}

where, $M(Path_W, P_W, D_W)$ denotes the sum of SLO metrics along $Path_W$ of workfkow $W$ with resource profile allocation given by $P_W$ and the input sizes for this specific instance of execution given by $D_W$, and $SLO(f_{i}^{p_i}, d_i)$ represents the SLO metric of function $f_i$ scheduled under the resource profile $p_j$ with input data size $d_i$.

\subsection{Workflow Cost Model}

The cost of a workflow is determined by the resource profiles assigned to its functions and the corresponding input data sizes processed during execution.
\begin{equation}
    Cost_W \ = \sum_{f_i \in W} C(f_{i}^{p_i}, d_i)
\end{equation}
where, $C(f_{i}^{p_i}, d_i)$ represents the cost to run function $f_i$ with resource profile $p_i$ with input size $d_i$.

\nocite{suavrthi_faas_1}
\subsection{Objective Function}

{
\begin{equation}
\label{obj}
\min Cost(W,P_W,D_W)
\end{equation}
\begin{equation}
\label{c2}
 \max_{Path \in \mathcal{PT}(f_i)}  M(Path, P_W, D_W)  \leq req^{slo}_{l_k}, \  \forall l_k \in L, \forall f_i \in l_k
\end{equation}}

where, Equation \ref{obj} formulates the objective of minimizing the total cost of workflow $W$ across all feasible resource profile assignments and function input data sizes.  Equation \ref{c2} ensures that, for each function $f_i$ at level $l_k$, the cumulative SLO metric along its worst case execution path from the workflow start does not exceed the level wise deadline $req^{slo}_{l_k}$.

The formulated problem is NP-hard, as it can be reduced from the classical multiple choice knapsack problem (MCKP). In this mapping, each workflow function $f_i$ corresponds to an item group, and each available resource profile $p_i \in RP$ represents a choice within that group. Selecting a resource profile determines both execution time and cost, analogous to weight and value in MCKP. The workflow level SLO constraint acts as the knapsack capacity, limiting the total execution time, while the objective is to minimize overall cost. Since selecting one configuration per function under a global time constraint directly corresponds to MCKP, the proposed problem is NP-hard.

The formulated problem complexity is further compounded by uncertainty in input data propagation across the workflow. When selecting a resource profile $p_i$ for a function $f_i$, the exact input sizes $(d_j, d_k, \ldots)$ of successor functions remain unknown, as they depend on the output produced by $f_i$ under the chosen configuration. At decision time, only the current input $d_i$ and the execution characteristics of predecessor functions are available. For example, consider a workflow segment $f_0 \rightarrow f_1$. Selecting a low-cost and potentially slower resource profile for $f_0$ may be sufficient when its output is small, allowing $f_1$ to execute quickly. However, if the output of $f_0$ is large, the execution of $f_1$ may be significantly delayed, potentially violating its level wise SLO $s_{l_1}$. This dependence of future performance on current decisions introduces a non causal relationship between resource selection and downstream behavior, significantly increasing the difficulty of the optimization problem.

\subsection{Profiling Data}
\label{sec:Profiling Data}

The profiling data categorizes the input sizes of each function $f_i$ into a set of typical input sizes. Furthermore, for each pair of a typical input size and a resource profile $p_k$, it provides the expected execution time and execution cost for function $f_i$. This profiling data serves as an input for all approaches discussed in the next section. While this data is obtained using the resource profile allocator executed on our testbed. 

Formally, given an input size $d$ for function $f_i$ and a selected resource profile $p_k$, we approximate the execution time $SLO(f_i^{p_k}, d)$ and execution cost $C(f_i^{p_k}, d)$ by identifying the typical input size in the profile that is closest to $d$ and retrieving the corresponding values.

\section{Solution Approach}

\subsection{Intuition for PCP and C-PCP}

This section outlines the Proportional Critical Path (PCP) and the proposed Correlation aware PCP (C-PCP) approach to highlight their differences and underlying intuition. Consider a workflow $W$ in which each function node $f_i$ is associated with a weight $w_i$, precomputed according to the respective approach. The objective is to dynamically assign resource profiles to each function during execution. The workflow is traversed in topological order, and upon reaching a function $f_i$, its input size and the execution history of its predecessor functions are available, enabling informed resource allocation decisions. 

To allocate a resource profile, a local time budget $t_i$, referred to as the subSLO, is computed for each function $f_i$, representing the maximum allowable execution time at that node. Based on this budget, the resource profile that minimizes cost while satisfying the execution time constraint $t_i$ is selected.

The subSLO is calculated based on the proportional contribution of the node to the remaining workflow. Specifically, the length of the critical path from the current node $f_i$ to the end of the workflow is computed using the assigned weights. The local time budget $t_i$ is then derived as follows:
\begin{equation}
t_i = \left( \frac{w_i}{L_{CP}} \right) \times T_{rem},    
\end{equation}
where $w_i$ is the weight of the current node, $L_{CP}$ is the length of the critical path from $f_i$ to the sink, and $T_{rem}$ is the remaining time available before the global SLO is violated. Thus, each node allocates the time proportional to its contribution to the critical path.

The critical distinction between PCP and C-PCP lies in how the node weights $w_i$ are allocated. In the standard PCP approach, this value is static and can be pre-calculated. Specifically, $w_i$ is defined as the average execution time of function $f_i$, derived by averaging the estimated execution times across all typical input sizes and available resource profiles in the profiling data (for each function separately).

In contrast, C-PCP employs dynamic node weights. This strategy analyzes the correlations between the input sizes of functions within execution instances. Consequently, for a specific execution instance, the weights are not fixed; they are updated dynamically as the workflow progresses. As actual input sizes are revealed, more information becomes available, allowing the approach to adjust the weights of downstream nodes. This adaptive approach results in a more precise calculation of the critical path. The upcoming sections formulate these ideas.

\subsection{Motivation for Correlation aware PCP (C-PCP)}

Figures \ref{fig:motivation} analyze raw resource profiling data and highlight the limitations of the PCP heuristic approach. By relying on static, grand average execution weights, PCP fails to capture input dependent performance variations, leading to suboptimal resource allocation. The contrast between static overall mean execution times and input specific means explains why global averages poorly predict individual executions and result in the observed 24.13\% cost gap.

\subsubsection{Resource Over-Provisioning}
\begin{figure}[tb!]
    \centering
    \includegraphics[width=0.24\textwidth, height=3.5cm]{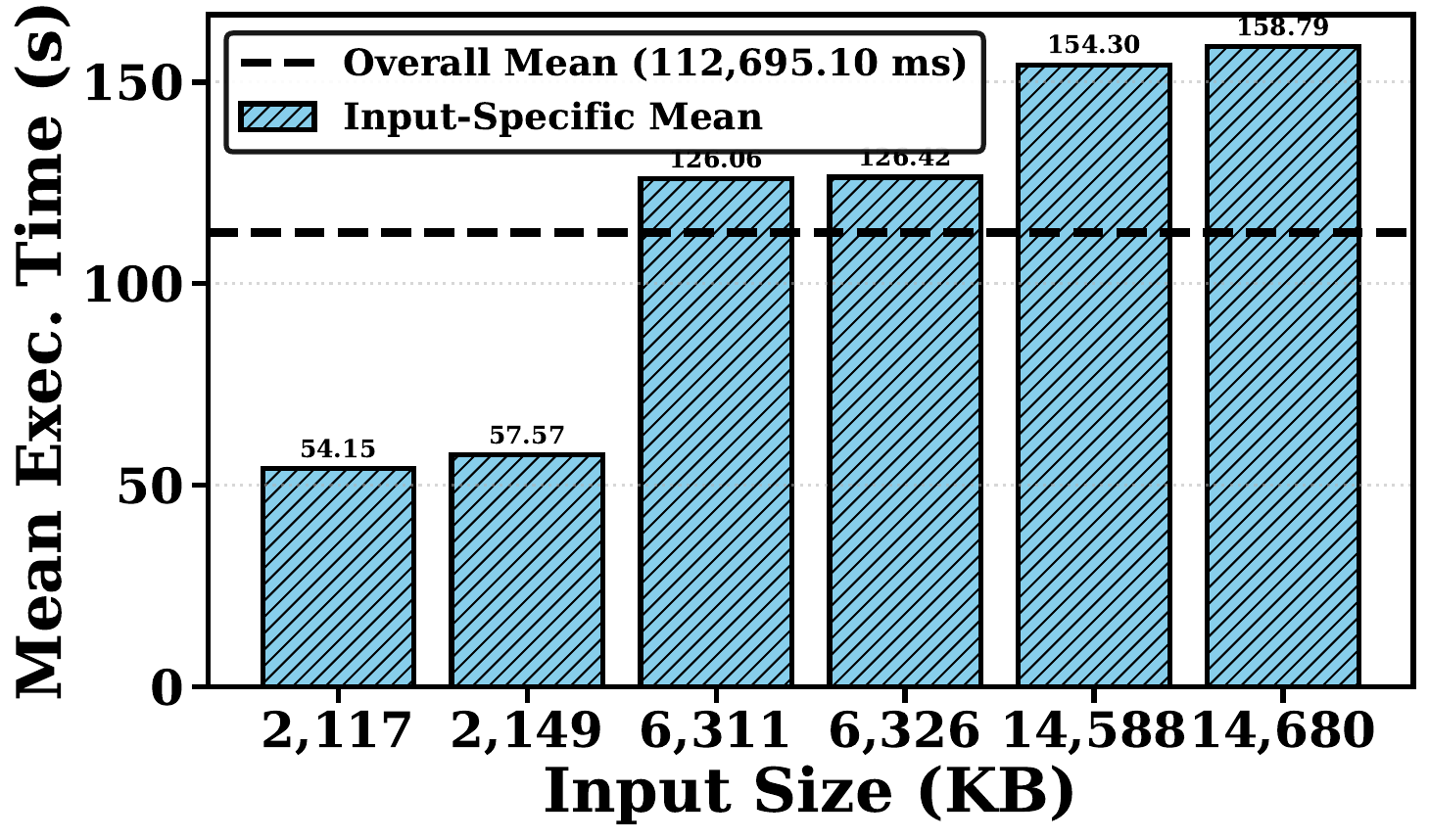}
    \includegraphics[width=0.24\textwidth,height=3.5cm]{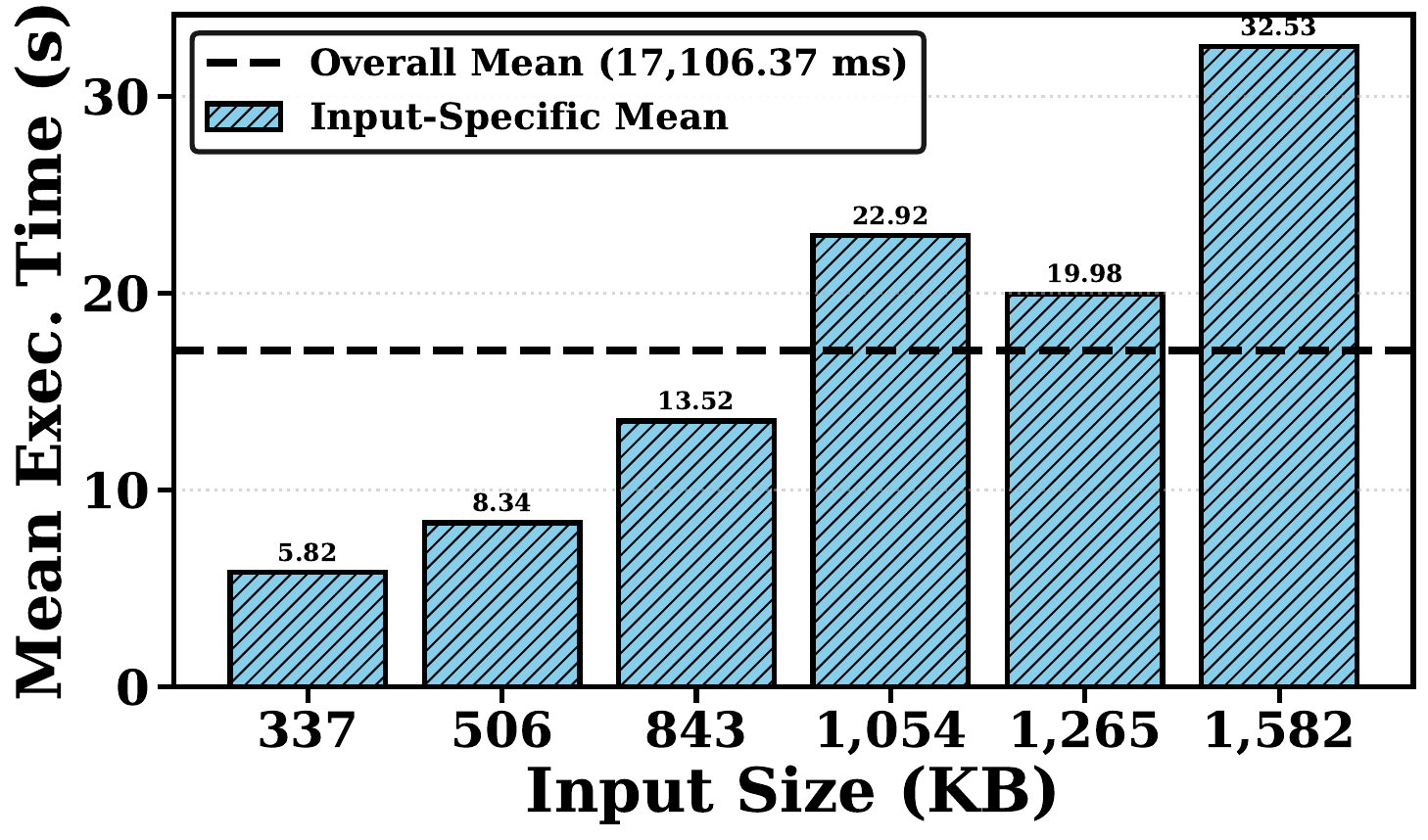}    
    \caption{Mean execution time for \texttt{step-5} (a function node) and  \texttt{step-25} (another function node).}
    %\autoref{fn:simulator}
    \label{fig:motivation}
    %\vspace{-0.2cm}
\end{figure}

As illustrated in \autoref{fig:motivation} for \texttt{step-5} (a function node), the overall mean execution time (17,106 ms) is substantially higher than the mean execution time observed for small inputs (e.g., 5,816 ms). When an execution involves correlated small inputs, the PCP heuristic nevertheless relies on the larger static weight, thereby underestimating future execution difficulty. This underestimation results in an overly generous subSLO allocation for the current function, unnecessarily consuming the available SLO budget and leaving insufficient slack for downstream functions, which increases the likelihood of an SLO violation.

\subsubsection{Resource Under-Provisioning}
As shown in \autoref{fig:motivation} for \texttt{step-25} (another function node), the overall mean execution time (112,695 ms) is substantially lower than the mean execution time observed for large inputs (e.g., 158,794 ms). When executions involve correlated large inputs, the PCP heuristic relies on the lower static weight and consequently overestimates future execution difficulty. This over-estimation leads to the assignment of an unrealistically tight subSLO for the current function, forcing the selection of the fastest and most expensive resource profile to avoid immediate violations, thereby resulting in unnecessary cost of over-provisioning. In contrast, C-PCP uses a correlation model to predict input specific execution behavior, enabling more accurate resource selection and improved cost efficiency.

\subsection{C-PCP: Resource Profile Allocation}

Algorithm \ref{alg:profiler} describes the resource profiling procedure used to select an appropriate resource profile for a function during workflow execution while respecting end-to-end SLO constraints. The algorithm operates incrementally at each workflow step by distributing the remaining SLO budget among downstream functions based on their predicted execution characteristics.

Given the current function $f$, workflow SLO $SLO_W$, and the elapsed SLO metric $m_{curr}$, the method computes a subSLO $s_f$ allocated to the function $f$ using the \textit{CalculateSubSLO} procedure and initializes tracking variables, associated metric and cost for the selected profile (Lines 1-3). Candidate resource profiles are filtered based on the current input size to obtain a reduced set of feasible profiles $TP_{f,x}$ (Line 4). For each candidate profile $pp_i \in TP_{f,x}$, evaluate SLO metric and monetary cost. Among the profiles that satisfy the allocated subSLO, select least cost profile, even in favor of lower execution time (Lines 5-9). If no candidate profile satisfies the subSLO constraint, the algorithm falls back to selecting the fastest available profile for the given input size to avoid immediate SLO violations (Line 11). The selected resource profile is then returned (Line 12).

The \textit{CalculateSubSLO} procedure identifies the critical path from the current function $f$ to the final node of workflow (Line 17). It computes a correlation aware mean-SLO contribution for function $f$ using the \textit{GetCorrelatedSloMetric} (Algorithm \ref{alg:cpcp_helper}) and determines the remaining SLO budget and calculates the proportional contribution of function $f$ relative to the total critical path weight (Lines 14-18). Note that $GetCorrelatedSloMetric$ simply returns an estimated node weight for the input function. The critical path is determined using the $\overrightarrow{CW}$ vector, which stores the pre-calculated node weights for each function. These weights are derived from the $GetCorrelatedSloMetric$ function. The \textit{GetSloMetric(cp)} simply sums up the \textit{GetCorrelatedSloMetric} weight for all functions along the critical path ($cp$).

\begin{algorithm}[tb!]

\footnotesize
\SetKwFunction{FCalculateSubSLO}{CalculateSubSLO}
\SetKwFunction{FGetTopProfiles}{GetTopProfilesForInputSize}
\SetKwFunction{FGetMatrices}{GetTransitionMatrices}
\SetKwFunction{FGetSloMetric}{GetSloMetric}
\SetKwFunction{FGetCost}{GetCost}
\SetKwFunction{FGetResProfile}{GetResourceProfile}
\SetKwFunction{FGetFastest}{GetFastestProfileForInput}
\SetKwFunction{FFindCritPath}{FindCriticalPath}
\SetKwFunction{FGetMeanMetric}{GetCorrelatedSloMetric}
\SetKwFunction{FFinalNode}{FinalNode}

\KwIn{Function $f$, Performance profiles $TP_f$, Workflow DAG $W$, Workflow SLO $SLO_W$,  Mean metrics $M_{mean}$, Current elapsed metric $m_{curr}$}
\KwOut{Selected resource profile $p$}

$s_f \gets \FCalculateSubSLO(f, SLO_W, m_{curr}, M_{mean} , T)$\;
$p \gets \text{nil}$\;
$m_p,c_p \gets \infty$\;
$TP_{f,x} \gets \FGetTopProfiles(TP_f, |d|)$\;
\ForAll{$pp_i \in TP_{f,x}$}{
  $m_f \gets \FGetSloMetric(pp_i)$; $c_f \gets \FGetCost(pp_i)$\;
  \If{$m_f < s_f$ \textbf{and} ($c_f < c_p$ \textbf{or} ($c_f=c_p$ \textbf{and} $m_f<m_p$))}{
    $p \gets \FGetResProfile(pp_i)$; $m_p \gets m_f$; $c_p \gets c_f$\;
  }
}
\If{$p = \text{nil}$}{$p \gets \FGetFastest(TP_{f,x})$\;}
\KwRet{$p$}\;

\SetKwProg{Fn}{function}{}{end}
\Fn{\FCalculateSubSLO{$f, SLO_W, m_{curr}$}}{
    $T \gets \FGetMatrices(\text{from Alg.~2})$\;
    $\overrightarrow{CW} \gets \text{Empty Vector}$\;
    \ForEach{$g \in W.\text{Functions}$}{
        $\overrightarrow{CW}[g] \gets \FGetMeanMetric(g, T)$\;
    }
    $cp \gets \FFindCritPath(f, \FFinalNode(W) , \overrightarrow{CW})$\;
    $m_f \gets \overrightarrow{CW}[f]$\; 
    $m_{\text{rem}} \gets SLO_W - m_{curr}$\;
    $f_{contrib} \gets \FGetSloMetric(cp) + m_f$\;
    $\mathit{ratio} \gets \frac{m_f}{f_{contrib}}$\;
    \KwRet $m_{\text{rem}} \cdot \mathit{ratio}$\;
    
}
\caption{Resource Profile Allocation}
\label{alg:profiler}
\end{algorithm}

\subsection{Input Datasize based SLO Correlation Matrix}

Algorithm \ref{alg:build_correlation} describes the construction of an online input data-size based SLO correlation matrix module that continuously learns input-output relationships between sequential workflow functions. The algorithm maintains a counter matrix $Count[i \rightarrow j]$ for each workflow edge $(f_i \rightarrow f_j)$, which is initialized with a suitable base value to mitigate data sparsity during early execution stages (Line 1). This initialization ensures that all input-output bin combinations are treated as equally probable before sufficient profiling data is collected.

During execution, the system continuously monitors workflow steps while the platform remains online. For each invocation, the algorithm records the input size to function $f_i$, identifies the corresponding successor function and extracts the output size produced by $f_i$ (Lines 3-4). The observed input and output sizes are then mapped to their closest input bins $r$ and $c$, respectively, using predefined representative input sets, and the corresponding transition counter is incremented (Lines 5-7).

At periodic intervals, the accumulated counters are normalized to construct transition probability matrices $T_{i \rightarrow j}$. For each workflow edge and each input bin $r$, the algorithm computes the total number of observed transitions originating from $r$ and normalizes each counter entry to obtain conditional probabilities (Line 11). Each matrix entry $T_{i \rightarrow j}[r][c]$ thus represents the learned conditional probability, which is subsequently used for correlation aware prediction of downstream input sizes.

A key advantage of this approach is its ability to handle cases where execution behavior depends not only on input size but also on input flags. In such scenarios, identical input sizes may lead to different execution times and costs depending on the flag value. The model addresses this by extending the definition of input bins to represent combinations of input size and flag states (e.g., True or False), rather than data size alone. By treating these cases as distinct bins, the model captures divergent execution patterns and ensures more accurate performance predictions.

\begin{algorithm}[tb!]
\footnotesize
\SetKwFunction{FGetClosestBin}{GetClosestInputBin}
\KwIn{$W$: Workflow DAG, $S_f$: Set of typical inputs for each $f \in W$}
\KwOut{$T$: Set of transition probability matrices $T_{i \to j}$}

$Cnt \gets \text{initialize all counters to } Suitable Base Value$\;
\While{system is online}{
    $x_{in}, f_i, f_j \gets \text{observeWorkflowStep}(W)$\;
    $x_{out} \gets \text{getOutputSize}(f_i, x_{in})$\;
    
    $r \gets \FGetClosestBin(x_{in}, S_i)$\;
    $c \gets \FGetClosestBin(x_{out}, S_j)$\;
    
    $Cnt[i \to j][r][c] \gets Cnt[i \to j][r][c] + 1$\;
    
    \If{time to update $T$}{
        \ForAll{edge $(f_i \to f_j) \in W$}{
            \For{$r \gets 1$ \KwTo $|S_i|$}{
                $Total(r) \gets \sum_{k=1}^{|S_j|} Cnt[i \to j][r][k]$\;
                \For{$c \gets 1$ \KwTo $|S_j|$}{
                    $T_{i \to j}[r][c] \gets Cnt[i \to j][r][c] / Total(r)$\;
                }
            }
        }
    }
}
\caption{Input Size based SLO Correlation Matrix}
\label{alg:build_correlation}
\end{algorithm}

\nocite{asahu_2}
\subsection{Correlated SLO Metric}

Algorithm \ref{alg:cpcp_helper} describes the procedure for computing a correlation aware SLO weight for a future workflow function $f_j$ based on learned input-output dependencies. The method begins by identifying the set of predecessor functions and initializing an accumulator to aggregate expected input sizes (Lines 2-3).

For each predecessor function, the algorithm estimates the expected contribution to the input size of function $f_j$. If a predecessor function has already been executed and its input size is known, the corresponding input bin $r_p$ is determined using the closest bin mapping (Lines 6-8).

The transition probability vector $T_{p \rightarrow j}[r_p]$, which captures the conditional distribution of output sizes from $f_p$ to $f_j$, is retrieved. This vector is combined with the representative input sizes of $f_j$ to estimate the expected input size contribution from each predecessor. The expected input size for a given predecessor function is basically the dot product of the probability and the size vector. If the input size of a predecessor is not available, the same procedure is applied recursively to that predecessor to obtain its expected input size. The resulting expectations are then aggregated across all predecessors (Lines 4-12). Notably, when functions are processed in topological order, such recursive computations can be avoided.

After processing all predecessor functions, the algorithm computes the mean expected input size for function $f_j$ by averaging the aggregated contributions. This mean value is mapped to the closest representative input bin of $f_j$, and the corresponding mean SLO metric obtained from profiling data is then returned for $f_j$ (Lines 13-15).

\begin{algorithm}[tb!]
\footnotesize
\SetKwFunction{FGetCorrelatedMetric}{GetCorrelatedMetric} 

\SetKwFunction{FGetClosestBin}{GetClosestInputBin}
\SetKwFunction{FGetTypicalInputSizes}{GetTypicalInputSizes}
\SetKwFunction{FGetClosestTypicalInput}{GetClosestInput}
\SetKwFunction{FGetMeanSloForInput}{GetMeanSloMetricForInput}
\SetKwFunction{FGetPredecessors}{GetPredecessors}
\SetKwFunction{FGetMeanInputBin}{GetMeanInputBin}

\SetKwProg{Fn}{function}{}{end}

% --- 2. Use \mathit{} for multi-letter variables ---
\Fn{\FGetCorrelatedMetric{$f_j, T$}}{
    $\mathit{Preds}(f_j) \gets \FGetPredecessors(f_j)$\;
    $\mathit{total\_exp\_size} \gets 0$\;
    
    \ForAll{$f_p \in \mathit{Preds}(f_j)$}{
        $r_p \gets \text{nil}$\;
        \If{$f_p \in \mathit{KnownInputSize}$}{
            $x_p \gets \mathit{State}[f_p]$\;
            $r_p \gets \FGetClosestBin(x_p, S_p)$\;
        }
        \Else{$r_p \gets InpBin(\FGetCorrelatedMetric(x_p, T))$\;}

       $P_{vector} \gets T_{p \to j}[r_p]$\;
        $S_{vector} \gets \FGetTypicalInputSizes(S_j)$\;
        $ExpSize\_Inp_{p} \gets P_{vector} \cdot S_{vector}$\;
        $\mathit{total\_exp\_size} \gets \mathit{total\_exp\_size} + ExpSize\_Inp_{p}$\;
    }
    $\mathit{MeanExpectedSize} \gets \mathit{total\_exp\_size} / |\mathit{Preds}(f_j)|$\;
    $InputBin \gets \FGetClosestTypicalInput(\mathit{MeanExpectedSize}, S_j)$\;
    \KwRet ($\FGetMeanSloForInput(f_j,InputBin)$ and $InputBin$)\;
}
\caption{Correlated SLO Metric}
\label{alg:cpcp_helper}
\end{algorithm}

\subsection{Theoretical Lower Bound}

To evaluate the proposed C-PCP approach, a dynamic programming based non-causal formulation is developed, assuming full prior knowledge of all function input sizes $D_W = \{ |d_0|, \ldots, |d_n| \}$. This formulation approximates a theoretical optimum and provides a reference metric for achievable performance. Each function is assigned to a level based on the length of the longest path from the start node $f_0$ to $f_i$, assuming unit edge weights. The workflow-level SLO $SLO_W$ is discretized into finite time units $t$ to enable tractable optimization. The dynamic programming (DP) state is defined as follows:

\begin{quote}
\textit{dp[l][t]}: The minimum cost required to execute all functions up to level $l$, such that their cumulative execution time does not exceed time $t$.
\end{quote}

The DP formulation allocates a portion of the total time budget to each level. For a given level $l$ and total time $t$, All possible allocations $t_l$ are assigned to level $l$ are considered, while allocating the remaining time $t-t_l$ to preceding levels. The transition is defined as follows:

{\footnotesize
\begin{equation}
\label{eq:dp_transition}
dp[l][t] = \min_{0 \le t_l \le t} \left( \text{MinCostForLevel}(l, t_l) + dp[l-1][t - t_l] \right)
\end{equation}}

The function $\text{MinCostForLevel}(l, t_l)$ computes the minimum cost of executing all functions at level $l$ by selecting, for each function, the least cost resource configuration whose execution time does not exceed the allocated budget $t_l$. This level based DP formulation simplifies the workflow into sequential level dependencies by assuming that all functions at level $l-1$ complete before those at level $l$ begin. Although this abstraction introduces approximation, it provides a reliable lower bound and serves as a strong benchmark for evaluating practical heuristics.

\subsection{Time Complexity Analysis}

Let $|W|$ denote the number of function nodes in the workflow and $|P|$ denote the number of available resource profiles. The time complexity analysis for the three approaches is as follows:

\begin{itemize}
    \item PCP: Since the node weights are static, the critical path lengths from each node to the sink and the corresponding subSLO ratios can be pre-calculated offline. Consequently, the online decision at each node $f_i$ strictly involves identifying the optimal resource profile that satisfies the local time budget. This search operation can be performed in $O(|P|)$ time. Therefore, the total time complexity for the entire workflow execution is $O(|W| \cdot |P|)$.
    \item C-PCP: Similar as PCP, but since the node weights are not static, C-PCP traverses the graph from the current node to sink node at every node to get the updated critical path. The updated complexity is $O(|W|^2 \cdot |P|)$
    
    \item DP Approach: Let $S_c$ denote the discretization step size and $G_{SLO}$ be the global SLO constraint. The time budget is divided into $K = G_{SLO}/S_c$ discrete intervals. The DP state space is proportional to the number of workflow levels $L$(bounded by $|W|$) multiplied by the number of time intervals $K$. However, to determine the optimal substructure (particularly at join nodes where the time budget is distributed across branches), the DP approach must iterate through possible time splits for each state. This results in a nested iteration over $K$, introducing a quadratic term. Additionally, at all nodes on a level, we evaluate $|P|$ resource profiles. Thus, the overall time complexity is analyzed as $ O\left(|W|^2 \cdot |P| \cdot \left(\frac{G_{SLO}}{S_c}\right)^2\right) $.
    
\end{itemize}

\section{Experimental Evaluation}

\subsection{Simulation Environment}

To ensure realistic evaluation conditions, we generate execution traces from a serverless workflow testbed deployed using Knative on Kubernetes platform. For each workflow, we containerize functions and deploy them as Knative services, enabling event driven execution and automatic scaling. We execute representative workflows and record runtime traces, including invocation events, execution delays, and resource utilization, while preserving workflow dependencies through standard communication mechanisms (e.g., HTTP triggers). We execute workflow functions for different typical input sizes from various workflows under multiple resource profile configurations to measure their execution time and cost; representative examples are summarized in Table~\ref{tab:exec_time_profiles}. All the experiments are conducted on a workstation with an Intel Core i5 processor, 16GB RAM, and a 1TB SSD. These collected traces captures the key runtime characteristics such as execution latency, cold-start delays, and platform induced overheads, providing a realistic basis for subsequent simulation and evaluation.

\begin{table}[tb!]
\footnotesize
\centering
\caption{Serverless Testbed and Experimental Setup}
\label{tab:exp_setup}
\footnotesize
\begin{tabular}{|l|l|}
\hline
\textbf{Category} & \textbf{Configuration} \\
\hline
Platform & Kubernetes + Knative serverless  \\
Processor & Intel Core i5 CPU \\
Memory\& Storage & 16GB RAM \& 1TB SSD \\
\hline
Workflow: Types, Size\& Model & 9, 4-42 functions and DAG model \\
Input Scenarios & Small, Medium, Large \\
\hline
Memory Profiles & 128MB - 3008MB \\
vCPU Range & 0.1 - 2 vCPU \\
Execution Time  & $\sim$5 ms - 200,000 ms \\
SLO Range & 1M ms - 9M ms \\
\hline
\end{tabular}
\end{table}

Utilizing the collected execution traces, we build our profiling data for each workflow. This data serves as the input for our developed simulator, which emulates the execution of serverless workflows under various configurations. To enable fair comparison with prior work, we implement the state-of-the-art PCP scheduling approach \cite{chunkfunc} within the same simulation framework. The simulator models function performance and representative input sets using comprehensive profiling data. The evaluation includes nine workflows, comprising both real-world applications and synthetic workloads, to assess the effectiveness of the proposed approach.
\footnote{The codebase is available at: \url{https://github.com/chandrashekhar14d/Adaptive-SLO-Aware-Configuration-of-Serverless-Functions-via-Workload-Prediction}\label{fn:simulator}}

\begin{table}[tb!]
\centering
\footnotesize
\vspace{0.4cm}
\caption{Execution Time (ms) across Resource Profiles (Memory-MB/vCPU) for Different Workflow Functions (Certain Examples)}
\label{tab:exec_time_profiles}
\renewcommand{\arraystretch}{0.98}
\setlength{\tabcolsep}{3pt}

\begin{tabular}{|l|r|r|r|r|}

\hline
\textbf{Workflow} & \textbf{Input Size} & \textbf{RP1} & \textbf{RP1} & \textbf{RP3} \\
 & (bytes)  & (256/0.5) & (512/1.0) & (1024/1.5) \\
\hline
MergeVideos(VideoPro) & 15451354 & 1264 & 467  & 497 \\ \hline
ValidateLog(LogPro)  & 2467840 & 43 & 39 & 64 \\ \hline
Markfaces(FaceDet)  & 345600 & 138753 & 141823  &  70959 \\ \hline
Step-1(Homogeneous) & 518400 & 15737 & 10698 & 13337 \\ \hline
Step-5(Random)   & 1620000 & 80 & 84 & 120 \\ \hline
Step-15(LoHighres)  & 864000 & 389091 & 158564 & 196081 \\ \hline
Step-20(HighLores)  & 345600 & 113 & 48 & 75 \\ 
\hline
\end{tabular}
\end{table}

\begin{figure*}[tb!] % Use flexible placement
    \centering
  \includegraphics[width=0.98\textwidth]{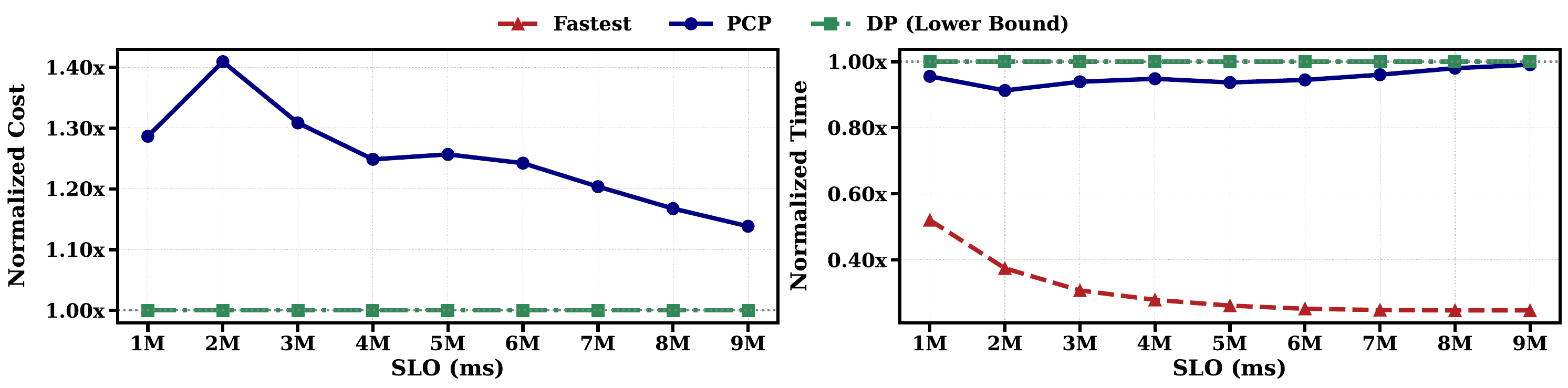}
    \caption{Overall performance comparison showing normalized cost (left) and normalized execution time (right).}
    \label{fig:overall_analysis}
\end{figure*}

% --- The ''6'' plot: Workflow Group 1 ---
\begin{figure*}[tb!]
    \centering
    \includegraphics[width=0.98\textwidth]{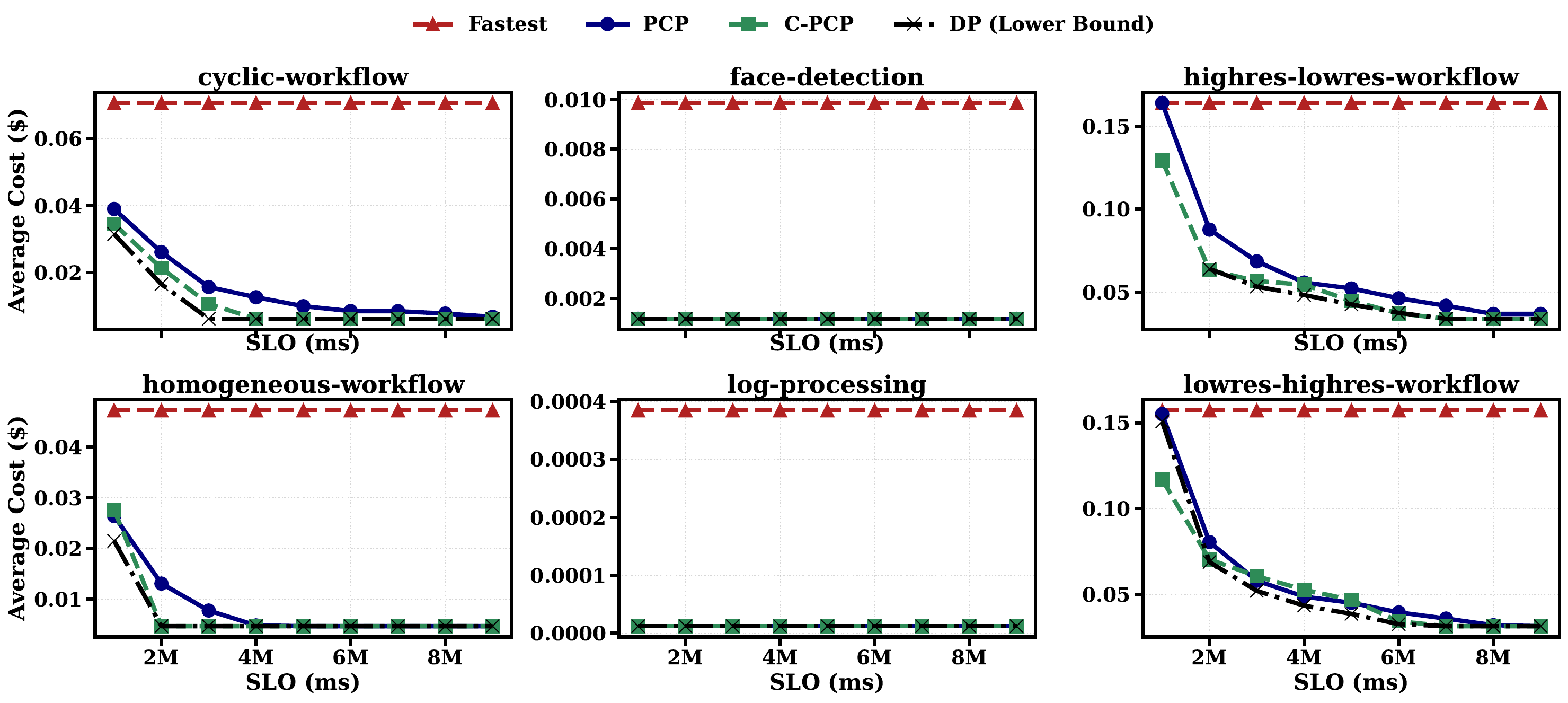}
    \caption{Cost vs. SLO for Workflows.}
    \label{fig:workflow_costs_1}
\end{figure*}

\subsection{Real-World Workflows}
The below workflows represent common serverless application scenarios characterized by variable input data sizes.

\begin{itemize}
\item LogPro (Log Processing): A workflow consisting of four functions that validates a cluster log file stored in Amazon S3 and extracts relevant statistical information.
\item VidPro (Video Processing): A four function workflow that removes unwanted segments from a video. It includes a parallel execution stage in which two instances of the same function encode separate video segments, followed by a final function that merges the encoded outputs.
\item FaceDet (Face Detection): A workflow comprising four functions that validates a video, normalizes it to a standard resolution, performs face detection, and annotates detected faces in the output video.
\end{itemize}

\subsection{Synthetic Workflows}
These six workflows are constructed using profiling results obtained from real-world functions to evaluate performance on longer and more complex workflow structures. Each workflow is evaluated under small, medium, and large input configurations.

\begin{itemize}
\item Homogeneous: A workflow comprising of forty functions arranged in a uniform sequence with medium resource requirements.
\item LoHiRes: A workflow comprising of forty functions arranged as a sequence of low resource functions followed by high resource functions.
\item HiLoRes: A workflow comprising of forty functions arranged as a sequence of high resource functions followed by low resource functions.
\item Random: A workflow comprising of forty functions arranged in a random sequence of low, medium, and high resource functions.
\item Cyclic: A workflow comprising of forty two functions arranged in a repeating cycle of low, medium, and high resource functions.
\item Staircase: A workflow comprising of forty two functions arranged in an increasing sequence of low, medium, and high resource functions.
\end{itemize}

\subsection{Compared Methods}

The performance of the proposed approach is compared against four baseline methods, each serving a distinct role in the evaluation.
\nocite{asahu_1}
The Fastest method is a naive baseline that always selects the resource profile with the minimum execution time, regardless of cost or SLO constraints. It serves as a practical performance lower bound (i.e., the lowest achievable latency) and a cost lower bound. The PCP-baseline represents the state-of-the-art heuristic and employs static, grand average weights to allocate subSLOs across the workflow. Its performance serves as the primary benchmark against which we evaluate improvements \cite{chunkfunc}. DP lower bound (approx.) corresponds to our non-causal, level based dynamic programming approximation. This method provides a theoretical cost lower bound by approximating an ideal resource profile assignment under full knowledge of future inputs. Finally, C-PCP represents our proposed contribution, which dynamically partitions the SLO slack by exploiting correlations between input data sizes and function execution times.

% --- The ''3'' plot: Workflow Group 2 ---
\begin{figure*}[tb!]
    \centering
    \includegraphics[width=0.98\textwidth]{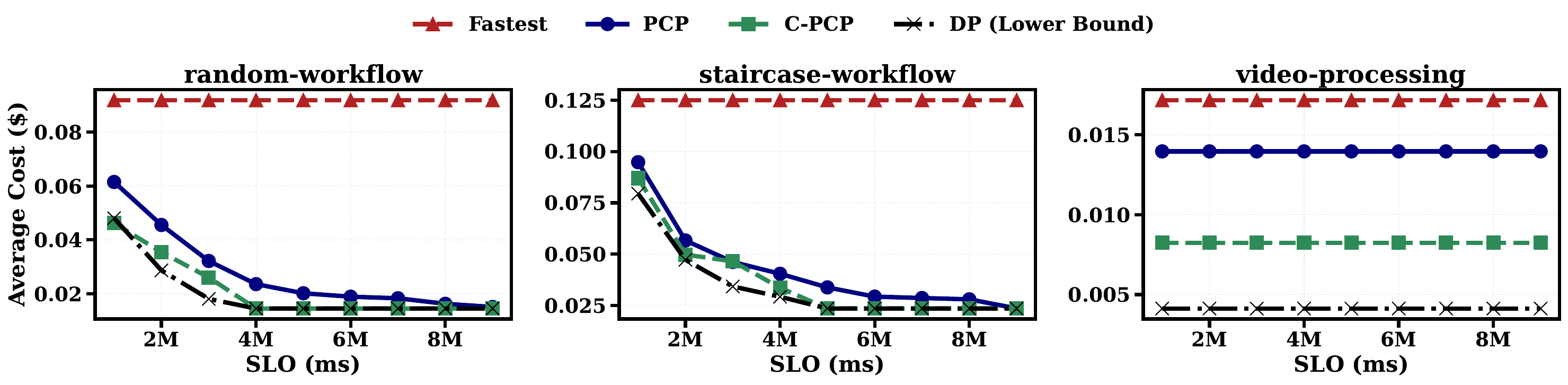}
    \caption{Cost vs. SLO for Workflows.}
    \label{fig:workflow_costs_2}
\end{figure*}

\textit{C-PCP Specific Implementation:} Differently from the conventional PCP method, the proposed scheme, denoted as C-PCP, involves another level of runtime information. That is, C-PCP requires online profiling for building the correlation model based on input sizes of functions, following \text{Algorithm \ref{alg:build_correlation}}. By definition, the structure holding the statistical dependency over each directed edge \((f_i, f_j)\) is called transition matrix. In our experiments, instead of doing the live profiling, C-PCP feeds these transition matrices as an additional input to the workflow topology and the scenario of execution. This allows the simulator to generate the weights for the adaptive nodes using Algorithm \ref{alg:cpcp_helper}. We can customize the transition matrices to accommodate the various test cases discussed earlier, such as high-to-high, low-to-low, and random correspondence.

\subsection{DP vs PCP Analysis}

The performance of the three strategies is evaluated by averaging results across all 729 simulation runs (nine workflows × three input scenarios × nine SLO settings). After excluding a small number of anomalous runs in which the DP approach fails to find a feasible solution due to the restrictive 1M ms SLO and returns an unbounded cost, the results provide a clear characterization of the cost–time tradeoff.

The cost analysis in \autoref{fig:overall_analysis} shows that the DP lower bound method results in a significantly lower average cost value of 0.021165 compared to the cost value of 0.027896 in the PCP method, which corresponds to a cost reduction of 24.13\%. At the same time, the average time taken by the DP method to execute is 2.25M ms, which is 10.30\% more compared to the 2.04M ms in the PCP method. These observations highlight the essence of optimization in serverless workflows, which focuses on optimizing cost while respecting the SLO constraints.

The DP approach leverages perfect, non-causal knowledge of future inputs to intentionally select slower but less expensive resource profiles, thereby efficiently utilizing available slack to minimize cost. In contrast, the PCP heuristic lacks visibility into downstream behavior and tends to over-provision resources by selecting faster, more expensive profiles than necessary. As a result, PCP achieves lower execution times but incurs significantly higher monetary cost.

\autoref{fig:overall_analysis} illustrates this behavior using normalized results so that workflows with widely different cost scales can be compared. Relative ratios that measure the optimality gap are obtained by normalizing the cost and execution time of each strategy for each of the 729 simulation runs against the corresponding DP lower bound values from the same run. The theoretical lower bound attained by the DP lower bound is represented by the 1.00× line in the normalized plots. The time plot illustrates the anticipated latency trade-off brought about by DP's cost-conscious resource selection, while the cost plot demonstrates that PCP  consistently incurs 1.2× to 1.8× higher costs than this baseline.

\subsection{C-PCP VS PCP Per-Workflow Cost Analysis}

Arising from the fact that the effectiveness of the C-PCP approach has a direct correlation with the integrity of the online profiling, in this instance, the integrity of the transition matrices, the ability to test this approach against a random event would be empirically incorrect. In this regard, for each set of transition matrices, a baseline scenario would be formulated by reverse engineering Algorithm \ref{alg:cpcp_helper}. However, it is unrealistic to assume that the correlations profiled will perfectly align with the actual correlations present during the execution of the program. To model the inaccuracies that would exist during a real-world profiling process, instead of testing the C-PCP against the perfect baseline, we have introduced noise within the baseline ,controlled by a deviation parameter (set to approximately 10-15\%). This method ensures that our evaluation measures performance under realistic conditions rather than idealized perfect prediction by accurately modeling the prediction errors expected in a production environment.

The evaluation process is repeated across all nine workflows, with results presented in \autoref{fig:workflow_costs_1} and \autoref{fig:workflow_costs_2}. For each workflow, a diverse set of transition matrices is considered, including high-to-high, low-to-low, and random correspondence patterns, and the results are averaged to ensure robustness.

Across all workflows, C-PCP consistently reduces the cost gap between the PCP heuristic and the DP approach. When execution closely aligns with the correlations learned in the transition model, C-PCP achieves performance comparable to the DP formulation. Consequently, C-PCP serves as an effective practical alternative, delivering near-optimal cost efficiency with significantly lower computational complexity.

\subsection{C-PCP Robustness Analysis}

To analyze the robustness of the C-PCP model, performance is evaluated under varying levels of deviation parameter $x$. To simulate a deviation of $x\%$, each element of the transition matrix $T$ is modified using the following stochastic process:

\begin{equation}
\label{eq:dp_transition1}
\begin{aligned}
\delta &\sim \mathcal{U}\left(-\frac{x}{100}, \frac{x}{100}\right) \\
T_{i,j}' &= \text{clamp}\left(T_{i,j} \times (1 + \delta), 0, 1\right)
\end{aligned}
\end{equation}

where $\delta$ is a random variable drawn from a uniform distribution. The operator $\text{clamp}\left(T_{i,j} \times (1 + \delta), 0, 1 \right)$ restricts the modified value to the valid probability range by setting it to 0 if it falls below 0, to 1 if it exceeds 1, and leaving it unchanged otherwise. To ensure that the properties of a stochastic matrix are maintained, specifically that the sum of probabilities in each row equals 1, a row-wise normalization is performed after the deviation and clamping steps:

\begin{equation}
\label{eq:normalization}
T_{i,j}^{\text{final}} = \frac{T_{i,j}'}{\sum_{k} T_{i,k}'}
\end{equation}

A higher deviation percentage introduces increased noise into the transition matrix, allowing for a robust sensitivity analysis of the model. While this analysis could involve deviating a specific scenario for a given set of transition matrices, we chose a different approach for comparative consistency. Since the standard PCP strategy is correlation agnostic and remains unaffected by transition probabilities, we held the scenario constant while deviating the transition matrices.

\begin{figure}[tb!]
    \centering
    %includegraphics[width=0.5\textwidth] 
    \includegraphics[width=0.48\textwidth]{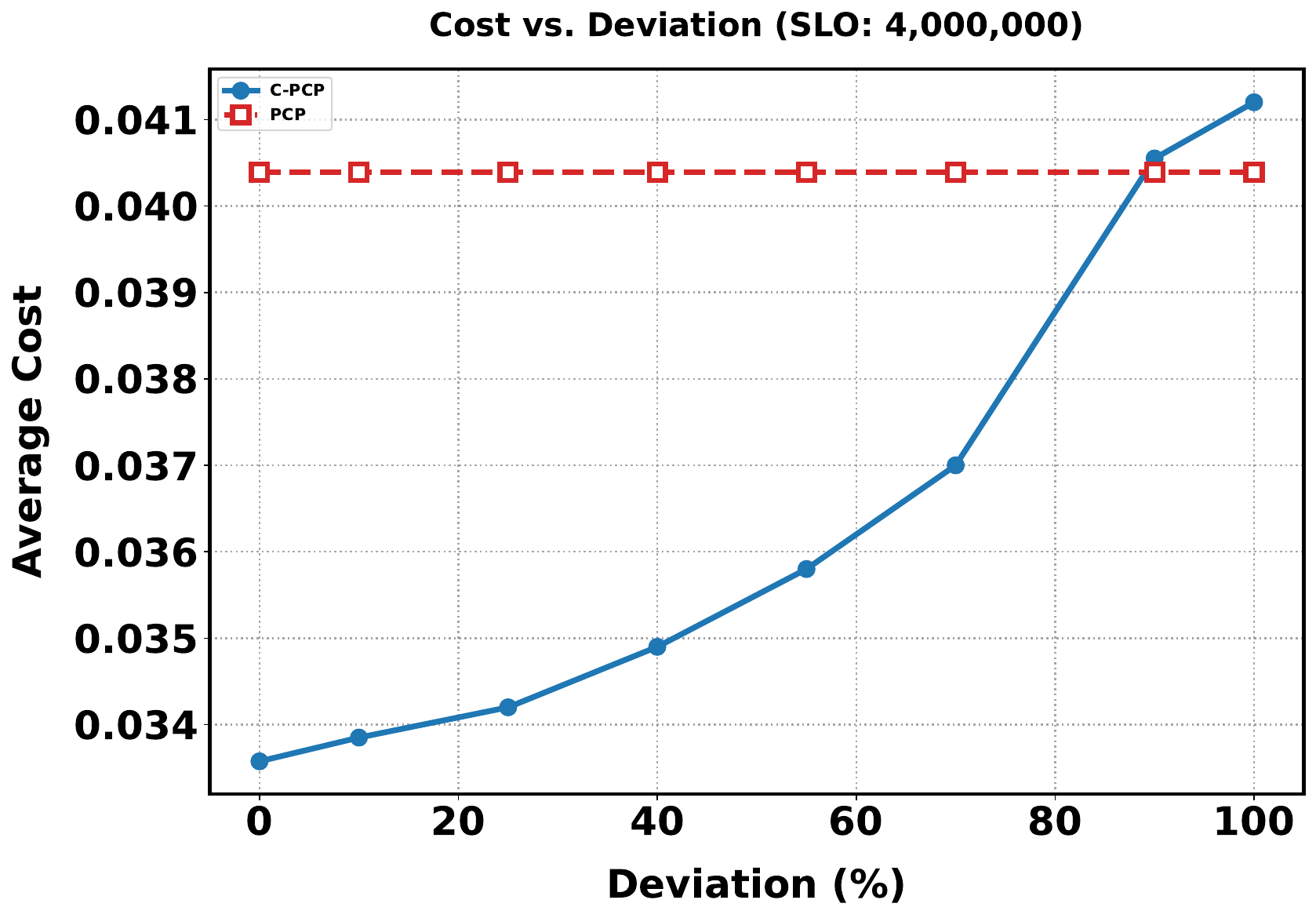}
    \caption{Deviation vs Average Cost.}
    %\vspace{10pt}
    \label{fig:deviation_vs_cost}
\end{figure}

The experiment was done  with a $4 \times 10^6$ ms SLO; however, consistent performance trends were observed across various other SLO (ms). These results are summarized in Figure \ref{fig:deviation_vs_cost}. As illustrated, the C-PCP model maintains significant cost improvements over the standard PCP approach even when subjected to parameter deviations as high as $60\%$-$70\%$. Even under extreme and unrealistic deviation levels exceeding $90\%$, the C-PCP model exhibited only marginally higher costs than the baseline PCP approach. Conversely, at lower deviation thresholds, the performance of C-PCP remained stable, with costs closely approximating the $0\%$ deviation case. This suggests that the model remains highly effective despite substantial uncertainty in the underlying transition probabilities.

\subsection{Execution Time}

To demonstrate the real-time feasibility and low overhead nature of the C-PCP approach, execution latency is evaluated across various SLO thresholds and compared with baseline strategies. A key requirement for any dynamic scheduling model is that its decision making process does not introduce significant latency into workflow execution. The results are summarized in Table \ref{tab:strategy_exec_time_ms}.

\begin{table}[tb!]
\centering
%\footnotesize
% Increases vertical row spacing for a taller, more readable table
\renewcommand{\arraystretch}{1.0} 
\caption{Comparison of Average Execution Latency (ms) across Incremental SLO Thresholds.}
\label{tab:strategy_exec_time_ms}
\begin{tabular}{|c|r|r|r|r|}
\hline
\textbf{SLO } & \textbf{C-PCP} & \textbf{PCP} & \textbf{Fastest} & \textbf{DP } \\
\textbf{(ms)} & \textbf{} & \textbf{} & \textbf{Resp.} & \textbf{Approach} \\
\hline
1M & 3.906 & 2.516 & 7.071 & 2183.156 \\
\hline
2M & 3.358 & 2.032 & 6.630 & 3952.445 \\
\hline
3M & 3.691 & 2.202 & 7.114 & 5828.016 \\
\hline
4M & 3.764 & 1.948 & 6.236 & 7860.863 \\
\hline
5M & 3.436 & 1.986 & 7.385 & 10048.438 \\
\hline
6M & 4.164 & 2.016 & 8.380 & 11825.464 \\
\hline
7M & 3.664 & 1.967 & 5.526 & 14132.143 \\
\hline
8M & 4.267 & 2.166 & 5.549 & 15676.618 \\
\hline
9M & 3.610 & 1.965 & 11.893 & 18302.890 \\
\hline
\end{tabular}
\end{table}

As demonstrated in Table \ref{tab:strategy_exec_time_ms}, the execution latency of C-PCP is nearly identical to that of the baseline PCP approach. To put this into perspective, while the defined SLOs are on the order of $10^6$ ms, our resource allocation approach barely requires $3$-$4$ ms to execute. This overhead represents less than $0.0004\%$ of the total time budget, confirming that the computational cost of C-PCP is negligible and entirely suitable for real-time applications. 

Notably, while the DP approach is significantly computationally intensive than the heuristic based models, its execution latency remains within $1$-$2\%$ of the total SLO. In such scenarios where function input sizes exhibit minimal variance and such overhead is permissible, the DP approach remains a viable candidate for achieving near optimality without compromising overall system deadlines.

\section{Conclusion and Future Work}

The problem of allocating resource profiles for serverless workflows in a cost effective manner while adhering to Service Level Objective (SLO) constraints was tackled in this work. We found that current input aware methods have a basic flaw in that they rely on static, average critical path weights, which are unable to account for the dynamic, input dependent data propagation that occurs within workflows. In order to compute a dynamic, input aware critical path and more precise subSLO allocation, we propose C-PCP, which uses online profiling data to build a correlation model that captures statistical relationships between the input and output sizes of sequential functions. A theoretical lower bound is obtained using a non-causal dynamic programming approach, providing a rigorous benchmark for assessing real-world heuristics.

Subsequent research will concentrate on verifying this work by conducting a thorough empirical assessment across a wider variety of real-world workflows, input distributions, and SLO configurations. Furthermore, expanding the correlation model to include cold-start effects and execution time variance, investigating adaptive profiling techniques to reduce online overhead, and assessing their efficacy in practical deployment scenarios.
\newpage
\setstretch{1.12}
\bibliographystyle{IEEEtran}
\bibliography{references}

\end{document}